\documentclass[sigconf]{acmart}

\usepackage{booktabs}
\usepackage{tabularx}
\usepackage{array}
\usepackage{xspace}
\usepackage{enumitem}
\usepackage{listings}
\usepackage{balance}
\usepackage{xcolor}
\usepackage{xurl}
\usepackage{graphicx}
\usepackage{tikz}

\acmConference[JAWs 2]{Journal Ahead Workshop with ASE 2026}{Workshop Date TBD}{Munich, Germany}
\acmYear{2026}
\copyrightyear{2026}
\acmDOI{}
\acmISBN{}

\title{Detecting Secret Agents}

\author{Romain Robbes}
\email{romain.robbes@labri.fr}
\orcid{0000-0003-4569-6868}
\affiliation{%
  \department{INP, LaBRI, UMR 5800}
  \institution{Univ. Bordeaux, CNRS}
  \city{Bordeaux}
  \country{France}
}

\author{Théo Matricon}
\email{theo.matricon@inria.fr}
\orcid{0000-0002-5043-3221}
\affiliation{%
\institution{Univ. Rennes, Inria, CNRS, IRISA}
\city{Rennes}
\country{France}
}

\author{Thomas Degueule}
\email{thomas.degueule@labri.fr}
\orcid{0000-0002-5961-7940}
\affiliation{%
  \department{INP, LaBRI, UMR 5800}
  \institution{Univ. Bordeaux, CNRS}
  \city{Bordeaux}
  \country{France}
}

\author{Andre Hora}
\email{andrehora@dcc.ufmg.br}
\orcid{0000-0003-4900-1330}
\affiliation{%
  \department{Department of Computer Science}
  \institution{UFMG}
  \city{Belo Horizonte}
  \country{Brazil}
}

\author{Stefano Zacchiroli}
\email{stefano.zacchiroli@telecom-paris.fr}
\orcid{0000-0002-4576-136X}
\affiliation{%
  \department{LTCI, Télécom Paris}
  \institution{Institut Polytechnique de Paris}
  \city{Palaiseau}
  \country{France}
}

\author{François Charoy}
\email{francois.charoy@loria.fr}
\affiliation{
\department{LORIA}
\institution{Université de Lorraine, CNRS, Inria}
\city{Nancy}
\country{France}
}

\begin{document}

\begin{abstract}
In late 2025, coding agents evolved from experimental tools to mainstream practice, enabling autonomous tasks like bug fixes, feature development, and codebase ports. Their adoption, estimated at 32–38\% in GitHub projects by mid-2026, marks a paradigm shift in software engineering. However, their activity is often partially observable, with some agents (``secret agents'') leaving no explicit traces, complicating Mining Software Repositories (MSR) studies and project policy enforcement. This work presents the first approach to detect such covert agent activity using lightweight repository metrics and scalable classification. Evaluation is challenging due to the lack of labeled data, so we employ heuristics to construct a high-quality dataset from repositories with known agent adoption. The first version of our commit-level classifier already reaches good performance, with an $F_1$ of almost 90\% on an unbalanced test set. Our method aims to support both research into coding agents' impact and practical needs like policy compliance.
\end{abstract}

\keywords{Coding agents, Mining Software Repositories}

\maketitle

\section{Introduction}

In the second half of 2025, coding agents have transitioned from promising experimental tools to established practice. Coding agents are conceptually simple: an LLM, provided with tools, that executes in a loop until it determines it has reached its goal. The agent provides the harness in which the LLM executes; it provides tool access (e.g., file read and write, command line access), user interaction, and approval for tool usage (via policy or user approval). Compared to LLM-based completion, the major change is the agent's autonomy: it is able to autonomously explore the code base, and given enough permissions, to autonomously implement a task, test it (iterating on it if needed), and submit it for review. The second differentiating factor compared to LLM-based completion is the scope of the tasks that this autonomy enables: LLM-based completion handled the writing of blocks of code; the tasks delegated to coding agents range from bug fixes to complete feature additions, up to entire ports of code bases. We are thus witnessing a major paradigm shift in the way software engineering is practiced. 

Such a paradigm shift has major implications and rightly deserves to be a major topic of study. 

One of the ways we can study this paradigm shift at a large scale is via Mining Software Repositories. Coding agents leave a lot of traces in software repositories: configuration and guidance files included in the repository; bug reports and their assignment; commit and pull request authorship \cite{robbes2026promises}. Several studies have analyzed this activity. Notably, one such study estimates the adoption of coding agents in GitHub projects, finding it at 32 to 38\% in June 2026, and rising \cite{robbes2026agentic}. This confirms that coding agents are indeed on a path to becoming ubiquitous.

MSR data seems ideal to address many research questions, particularly at scale. Many research questions need answers, to give only two examples among many others: Does the use of coding agents lead to maintainability issues \cite{he2026a}? Do particular usage patterns, such as using agent guidance files, lead to better outcomes\cite{lulla2026a}?  

Unfortunately, coding agent activity is only partially observable \cite{robbes2026promises}. The traces that coding agents leave depend on the agent's capabilities and configuration, and on the developer's workflow. While several agents (e.g., Claude, Copilot) can commit on the developer's behalf and leave a co-authorship trailer when they do so, this is not the case for all the agents (e.g., Codex, Pi). In addition, these settings can be trivially disabled. This means that development activity that is not explicitly marked by agents is not necessarily human-authored. We call this kind of usage \emph{secret agents}. 

If it is broad, secret agents will impact MSR studies of coding agent activity, as we can no longer be certain that ``\emph{absence of evidence is evidence of absence}''. In addition, secret agent activity can be problematic for projects that would wish to know if outside contributions are made by agents or not, as some projects have strong policies on the matter \cite{hora2026ai}. As such, detecting secret agents is primordial, both to study the impact of coding agents in practice, and as an assistance for projects that might want to detect them for practical purposes, such as to enforce their contribution policies. 

We present the first approach (to our knowledge) to detect such ``secret agent'' activity. Our approach uses lightweight signals (metrics from software repositories) to classify commits as agent-authored or not. This choice is intentional, as it enables the application of the approach at scale. 

A particular challenge is the one of evaluation: secret agents are secret by definition. This makes it challenging to obtain true negative data, making this a positive-unlabeled classification \cite{elkan2008learning}. We pay careful attention to dataset construction and evaluation: we employ heuristics to build a high-quality training dataset in an automated setting, which we use in ths initial evaluation. We built this dataset from the list of repositories identified in  our adoption study~\cite{robbes2026agentic}, in which we detected projects adopting coding agents, and contrasted them with projects for which they found no traces of adoption.


This initial work evaluates the following research questions:
\begin{itemize}
    \item \textbf{RQ1, initial performance:} What is the performance of our secret agent classifier on our initial evaluation set?
    \item \textbf{RQ2, ablations:} How do different sets of metrics affect performance of the classifier?
\end{itemize}

This work is a first step towards our broader goal. We plan to extend it with the following two research questions
\begin{itemize}
    \item \textbf{RQ3, external evaluation:} How does the classifier perform in highly realistic scenarios (can it detect ``true secret agents'')?
    \item \textbf{RQ4, revised adoption:} How does our adoption study \cite{robbes2026agentic} changes when we account for ``secret agents''?
\end{itemize}


\section{Background}
\subsection{Related work}

\paragraph{Detecting AI-generated code}

The growing use of large language models in software development has motivated substantial research on distinguishing AI-generated code from human-authored code. Most existing approaches formulate this problem as a binary classification task over a completed source-code snippet. Early studies demonstrated that generated code contains detectable stylistic and statistical regularities. Idialu et al.~\cite{idialu2024a}, for example, use code-stylometry features and machine-learning classifiers to distinguish human solutions to CodeChef, from solutions generated by GPT-4. Their results suggest that authorship signals remain present even after excluding easily manipulated features such as whitespace and empty lines. Similarly, Nguyen et al.~\cite{nguyen2024a} introduce GPTSniffer, a CodeBERT-based classifier trained to identify ChatGPT-generated source code. Their evaluation highlights the importance of matching the detector's training distribution to the target programming context: performance improves when training and testing examples concern similar tasks or when human- and AI-generated solutions are available as paired samples.

Other work explores detection signals that do not depend exclusively on supervised code embeddings. Xu and Sheng~\cite{Xu2024a} exploit the observation that machine-generated code may have lower and more uniform perplexity than human-written code. Their method applies targeted masking and combines overall perplexity, line-level perplexity variation, and burstiness to detect generated programming assignments. Shi et al.~\cite{shi2025a} systematically examine differences in lexical diversity, conciseness, naturalness, and syntactic structure between human and machine programmers. Based on these observations, they propose DetectCodeGPT, which perturbs code through syntactically informed insertion of spaces and line breaks rather than relying on natural-language perturbations commonly used by text detectors. 
More recently, Ashkenazi et al.~\cite{ashkenizi2025a} argue that the token distributions of human- and LLM-generated code overlap considerably when not conditioned on anything. 
Their zero-shot Approximated Task Conditioning method reconstructs a likely programming task from the code and evaluates token-level entropy conditioned on that task, thereby using the relationship between a solution and its presumed specification as an additional detection signal.

Several empirical studies, however, demonstrate that high performance within a particular dataset does not necessarily translate into robust real-world detection. 
Wang et al.~\cite{wang2024a} evaluate thirteen commercial and open-source detectors on a large dataset covering code generation, code summarization, and software-related question answering. 
They find that detectors generally perform worse on code than on natural-language content and that, although domain-specific fine-tuning improves performance, cross-domain and cross-model generalization remains difficult. 
Suh et al.~\cite{suh2025a} reach a similar conclusion after evaluating existing detectors and alternative representations based on fine-tuned language models, static code metrics, and abstract-syntax-tree embeddings. Although their best model improves over prior detectors, their results show that current techniques are not yet generalizable for reliable deployment across unseen models and programming settings. 

Dataset construction has consequently become an important research direction. Demirok et al.~\cite{demirok2025a} introduce MultiAIGCD, which covers Python, Java, and Go code generated by multiple LLMs under different prompts and usage scenarios. In addition to generating complete solutions from problem statements, the dataset includes more realistic forms of assistance, such as repairing runtime errors and correcting incorrect outputs in initially human-written programs. This broader design is significant because real development artifacts are often neither entirely human-authored nor entirely machine-generated. Nevertheless, even these datasets primarily attach labels to individual code snippets; they do not model the temporal sequence of interactions, edits, tool invocations, tests, and repository operations through which an autonomous or semi-autonomous coding agent produces a final change.

Another application of AI-generated-code detection is programming education. Both Xu and Sheng~\cite{Xu2024a} and Idialu et al.~\cite{idialu2024a} study assignment-level detection, where generated solutions may indicate unauthorized assistance. Ramachandra et al.~\cite{ramachandra2026a} train conventional machine-learning models on student submissions and corresponding LLM-generated C++ solutions from introductory programming courses. Their objective is to support early identification and intervention when novice programmers submit work produced largely by generative models. 

Beyond identifying individual snippets, Daniotti et al.~\cite{daniotti2026using} apply a neural code classifier at scale to estimate the diffusion of generative coding tools across more than 30 million GitHub contributions. Their work demonstrates that code-level predictions can be aggregated to study adoption and its relationship with developer productivity and technical exploration. This shifts the unit of analysis from isolated assignments to longitudinal repository activity. However, the underlying inference still depends primarily on whether committed functions resemble synthetic code. Consequently, it may miss agent activity when generated code has been substantially edited, or when an agent performs maintenance or repository-management tasks without introducing distinctive code. 

The works above focus on detecting whether an individual snippet is AI-generated, based on its contents. Our work is different, as we focus on commits (larger units), and we use activity metrics, coupled with commit message measurements, rather than the contents, which is a completely different set of dimensions. The context is different, as we focus on the agentic scenario as a priority.

\paragraph{Other work}

Recent studies have begun to move from controlled snippet classification toward the analysis of AI activity in real-world repositories. Ji et al.~\cite{ji2026a} apply several existing detectors to code and comments extracted from company- and community-maintained repositories between 2021 and 2025. Rather than proposing a new detector, they use detector outputs as proxies to study the prevalence and characteristics of potentially LLM-generated artifacts, reporting differences in their temporal evolution, location, duplication patterns, and association with known bugs. 
However, because the study lacks ground-truth information about actual LLM usage, its conclusions remain dependent on the reliability of content-based detectors and do not directly establish whether an agent participated in producing a change. 
Ghaleb~\cite{ghaleb2026a}, in contrast, investigates whether different AI coding agents leave distinguishable repository-level fingerprints. Starting from pull requests already known to be agentic, the study analyzes 33,580 pull requests produced by five agents using features derived from commit messages, pull-request structure, and code characteristics, achieving a reported multi-class F1-score of 97.2\%. This work demonstrates that coding agents can exhibit distinct behavioral signatures, but assumes that agent involvement is known beforehand and focuses on attributing an agentic contribution to a particular tool.

\paragraph{Watermarking}

Instead of detecting that a contribution was AI-generated, another possibility is to mark it at the source. For images or PDF files, this is possible via embedding metadata. For raw text, this is more challenging as there are no obvious way to embed such a watermark so that it can not be trivially removed. While an extensive coverage of watermarking is beyond the scope of this paper, SynthID-text \cite{dathathri2024scalable} is an approach that is used in practice for the Gemini family of models. Anthropic is also starting to use SynthID-text for it's Claude family of models \cite{claude_synthID}. SynthID works by altering the LLM's token sampling, altering the probability of the generated tokens in specific points of the text to bias towards some specific choices, in a way that is ``not distinguishable to readers'' (e.g., choosing words with similar meanings, such as picking ``overcast'' over ``grey'' to complete the sentence ``The weather today was cold and ...'' \cite{claude_synthID}). SynthID uses a key; given a fragment of text and the key, a detection algorithm can estimate the probability that a given text was generated using a specific SynthID key, with confidence increasing for longer texts. SynthID relies on the possibility of selecting semantically similar words, which is less common in very factual texts, or in source code (except comments).

Detecting agents based on watermarking is not yet practical, since it would rely on all the model providers implementing watermarking globally, and providing tools to detect the watermarking. Of note, each LLM provider can only detect that its models have generated text, since they have to know the key that was used to generate the text. As such, detecting agentic use based on watermarks would also incur queries to multiple providers for each fragment, which limits the practicality of the approach at scale.

\subsection{The partial observability of coding agents}



Traces are usually left by coding agents, but they do not offer a complete view of their activity. We refer to this as the peril of \emph{partial observability} of coding agent traces \cite{robbes2026promises}. A compounding factor to this is the \emph{diversity} of coding agents, each of which may share different information. As such, there is a wide range of missing information, coming from several dimensions.

Most importantly, the workflows of agents and individual developers differ, and may share different information. Some agents may not support committing on behalf of the developers and, even when they do, developers may not be willing to adopt this workflow, and may instead commit manually. For the agents that can commit on behalf of a developer, while several agents sign co-authored commits via a \texttt{Co-Authored-By:} commit trailer by default (such as Claude Code), others do not (such as Codex). 

Even if a developer does use an agent that can commit on their behalf, they may not be willing to advertise it. If present, disabling the attribution is usually easy. For instance, while Claude Code  will co-sign commits by default, its configuration has some settings to disable this feature, or to change the default authorship attribution. The setting that regulates the visibility of the attribution is often not visible at the repository level (it is common that the configuration files are placed outside the repository, or, if inside the repository, are not committed due to the presence of a \texttt{.gitignore} file). 

As a consequence of partial observability, our study of coding agent adoption finds that more than one third of projects that have markers of usage of coding agents at the file level do not have any markers at the commit level \cite{robbes2026agentic}. In addition, some projects may have some markers at the commit level, but may have disabled attribution at one point (or switched to another agent that does not sign commit). Such projects may look undistinguishable from projects that have stopped using agents, but should not be treated the same.

The peril of partial observability manifests itself in other ways: in particular, while file-level markers (e.g., \texttt{AGENTS.md} are reliable indicators, a sizable proportion of projects put all their project-specific agent guidance files in a \texttt{.gitignore} file ($\approx$ 20\% of file-level adopters); others may have only generic guidance files, which may be stored outside of the repository, and thus have no file adoption markers in the repository at all (roughly half of all adopters in our study have adoption at the commit level only). Thus, a proportion of repositories may have adopted coding agents, but have no visible signs of adoption, either at the file or at the commit level. This proportion is unknown.

\subsection{Reasons to hide coding agent activity}

While there are legitimate reasons to document coding agent activity, including the usefulness to know a contribution was AI-assisted when reviewing it (which makes it a common requirement in AI contribution policies \cite{hora2026ai}), there are various reasons to \emph{hide} coding agent activity. Some developers do not think that tools should be seen as commit authors, and thus object to its inclusion \cite{copilotbugreport}. Another is that some people have a negative perception of AI usage, and may react strongly to its presence, as seen, for instance in reactions to AI usage in the \texttt{rsync} project \cite{rsyncbugreport}.  This leads other people to predict the effect of these strong negative reactions:
\begin{quote}
``[...] the only thing they will accomplish by pressuring the rsync maintainers, is to discourage everyone else from responsibly disclosing their use of AI. You’re just going to make people disable Claude attribution on their commits to avoid drama.'' \cite{hncomment}.    
\end{quote}

Other reasons for hiding agent activity may be that some projects enforce the \emph{removal} of AI attribution, such as Kubernetes~\cite{kubernetes_ai_guidance} and systemd~\cite{systemd_ai_guidance}: 
\begin{quote}
``Listing AI tooling as a co-author, co-signing commits using an AI tool, or using the assisted-by, co-developed or similar commit trailer is not allowed.'' \cite{kubernetes_ai_guidance}
\end{quote} 

\begin{quote}
``AI tools CANNOT be treated as author, co-author or be credited in any way that would suggest any ownership over the contribution.'' \cite{systemd_ai_guidance}
\end{quote}

Other projects have similar policies (e.g., \cite{psf_requests_ai_policy, k3s_contributing}).

%

\section{Methodology}
\label{sec:methodology}

\subsection{Dataset construction}
\label{sec:dataset}

Our starting point is our previous work on mining coding agent activity to study their adoption \cite{robbes2026agentic}. In this previous study, we crawled close to 130,000 GitHub repositories created before 31/08/2025 to look for signs of coding agents, based on heuristics \cite{robbes2026promises}. We also crawled close to 13,000 additional GitHub repositories (created between 31/08/2025 and 01/04/2026) for a followup study \cite{robbes2026very}. Heuristics include the presence of configuration files, as well as commits co-authored by agents, and pull requests authored by agents that we subsequently mapped to commits. In these studies, projects belonged to one of four categories:
\begin{description}
\item[File-level adopters:] The project was identified as using coding agents based on the presence of coding agent configuration files (e.g., \texttt{AGENTS.md, CLAUDE.md} or directories (e.g., \texttt{.cursor/}, \texttt{.kiro/}, either in the project's repository, or in its \texttt{.gitignore} file (in which case we know the file is present, but not its content). 
\item[Commit-level adopters:] Adoption visible at the commit level:  as advertised by the \texttt{Co-Authored-By:} trailer (e.g., \\ \texttt{Co-Authored-By: Claude Code <noreply@anthropic.com>}), or via pull requests branch names (e.g., \texttt{codex/}, \texttt{vibe/}), and then mapped back to commits on the main branch.
\item[File and commit-level adopters:] Adoption visible at both levels: the projects has signs of both file-level and commit-level adoption.
\item[Non adopters:] No signs of adoption: the project has no signs of adoption that we can observe.
\end{description}

To train a classifier at the commit level, we need actual, reliable labels at the granularity level. The reliability of the labels is a key concern. While our previous work identified a very low rate (~2\%) of false positives among (positive) commits detected by our heuristics \cite{robbes2026agentic}, the situation is different for the \emph{negative} commits, as there is a real risk that these commits are the very ``secret agent'' activity that we wish to detect! 

To mitigate this risk, we implement several filters that reduce the probability that negative commits are actually ``secret agents'':
\begin{itemize} 
\item We exclude from the dataset any project that is a file-level only adopter, as there is a very high risk that the negative commits contain ``secret agent'' activity.
\item Our most reliable source of negative commits is the non adopter projects, as they have no visible sign of agentic activity. There is however a possibility that they are ``secret agents''. To mitigate this risk, we only include commits authored between January and June 2025. As we observed on our adoption study \cite{robbes2026agentic}, the adoption rate was much lower in the early month of 2025, with raises the probability that negative commits are indeed negative commits.
\item While projects that exhibit commit-level agent activity have clearly labeled commits, there is no real guarantee that the negative commits are indeed negative commits. On the other hand, excluding all negative commits from these projects is not ideal either as it could include bias (all commits from positive projects would be positive). For these projects, we include negative commits if they were authored before a project's earliest identified adoption date of coding agents (at the file or commit level). We add a one-month buffer for additional safety (we only include negative commits if they are authored at least one month before the project's adoption date). 
\end{itemize}

With these filters, we are confident that a low portion of our selected commits are false positives or false negatives. Another strategy to avoid false negatives would be to select commits that were authored before coding agents existed. We did not implement this so far. The main reason is that if we want to include only commits free from any kind of AI, we would need to go back as far as 2020-2021. Then there would be a significant age difference between the positive commits (starting in 2025) and the negative commits (at most 2021), which could also bias the results. Future work may test whether including older commits leads to improvements.

We select projects from our original study with at least 10 commits on the study period (between 01/01/2025 and 31/05/2026). This leaves us with ~20,000 projects that have some positive commits (and negative commits). We select a similar amount of ``non adopter'' projects as source of negative commits. To avoid very large projects dominating the dataset, we extract at most 1,000 commits per projects. For positive projects, we prioritize positive commits, and add negative commits up to reaching the 1,000 commits limit. We exclude commits authored by known bots such as dependabot via a manually curated list of bots from our previous work \cite{robbes2026agentic}.


Table~\ref{tab:dataset_stats} summarizes the dataset composition. The dataset spans \emph{40,043} open-source projects, ensuring broad representation across languages, domains, and development practices. From these projects we extract 5,846,070 commits that pass our filtering criteria. Among these, 1,666,930 (28.5\%) are labeled as AI-authored (positive) and 4,179,140 (71.5\%) as human-authored (negative), reflecting a roughly 1:2.5 positive-to-negative ratio. Importantly, commits that are identified via \texttt{Co-authored-by:} heuristics have their \texttt{Co-authored-by:} commit trailers removed, so that the features can not rely on it.

\begin{table}[h]
\centering
\small
\caption{Dataset statistics}
\begin{tabular}{lrr}
\toprule
\textbf{Metric} & \textbf{Count} & \textbf{Ratio} \\
\midrule
Projects & 40,043 \\
\hline
Commits (total) & 5,846,070 & 100\% \\
AI-authored commits (positive) & 1,666,930 & 28.5\% \\
Human-authored commits (negative) & 4,179,140 & 71.5\% \\
\bottomrule
\end{tabular}
\label{tab:dataset_stats}
\end{table}

\subsection{Features}
\label{sec:features}
The goal of this work is to build a \emph{lightweight} classifier to determine if a commit is authored by an agent or not. We want lightweight classifiers, as they can easily scale to large amount of data (\textasciitilde130,000 repositories, possibly hundreds of millions of repositories in Software Heritage~\cite{di2017software}). We refrain from using deep learning classifiers such as BERT \cite{devlin2019bert}, even though they have seen success in software engineering \cite{prenner2021making}, out of overfitting concerns. If adoption is broad in terms of topics \cite{robbes2026agentic}, some topics are more represented than others (particularly AI topics): a classifier might associate AI topics with coding agent usage.  Instead, we extract features from the commit, as well as previous and next commits in the repository (aspects that go beyond the single commit). The features are computed on limited git repository information for scalability: commit metadata; commit message; file and line statistics (via \texttt{--numstat}, but no diffs); and GitHub pull requests metadata and messages. Importantly, the features do not include the date of the commit. Note that to compute the features that rely on sequences of commits (such as the time interval between successive commits), we require to process all the commits in the branch of interest (the main branch), even if we use a subset of the commits in the final dataset.

We describe the features we extract next. They include both metrics on commits and pull requests, as well as heuristics, primarily on the content of a commit message or a sequence thereof.

\subsubsection{Commit-level metrics}
We define several types of metrics:

\begin{description}
\item[Commit size metrics] measure the magnitude and scope of changes in a single commit (lines added, removed, files changed).
\item[Message content metrics] capture characteristics of the commit message text (length, number of list items).
\item[Temporal metrics] measures time distances to neighboring commits, regardless of author (distance between the commit and the previous/next 1, 2, 3, 4, and 5 commits).
\item[Temporal metrics (same author)] are similar, but restricted to commits by the same author. We add the average interval between the 5 previous/next commits by the same author.
\item[Author activity] aggregates author activity within a single calendar day (commits per day, lines added/deleted per day, files changed per day), as well as coding velocity (lines added/deleted per minute since the previous commit).
\end{description}

\subsubsection{Pull Request metrics}
These metrics are only defined for commits that can be traced back to a pull request (PR). Some are specific to the commit, others apply to all the commits of the PR.

\begin{description}
    \item[Scope metrics] measure the overall size and complexity of the PR (lines added/deleted, files changed, number of commits, commit size variance).
    \item[PR message metrics] capture characteristics of the PR's descriptive content and metadata (title and message length, number of labels, presence of code blocks, number markdown formatting elements).
    \item[Commit position] describes where a commit falls within the sequence of commits in a PR (commits before and after, position ratio).
    \item[Temporal Uniformity] measures patterns and regularity in the timing of commits within a PR (duration of the PR, commit time spacing, commits per hour, presence of bursts). 
    \item[Authorship] captures patterns of who authored commits (commits by the PR author, number of authors, co-author density).
    \item[Other patterns] that may indicate AI-generated activity (code churn ratio, average commit message length, presence of a large single commit, commit message similarity).
\end{description}

\subsubsection{Heuristics}

We define several categories of heuristic signals for detecting agent-generated commits:

\paragraph{Message structure and formatting} These heuristics capture how the commit message text is organized and laid out.
\begin{description}
\item[Markdown and list organization] detect the presence of numbered lists, bold headers, section formatting, and dense list structures.
\item[Template and format] measure strict adherence to conventional commit format templates, heavy use of labels, sections, and markdown blocks.
\item[Enumeration and checklist style] flag metric-heavy language with percentages and before/after comparisons, or messages that read as a checklist of imperative actions.
\end{description}

\paragraph{Linguistic style and register} These heuristics analyze the vocabulary, tone, and writing quality of the commit message.
\begin{description}
\item[Narrative and marketing language] detect descriptions of what features do rather than what code changed, and the use of superlatives and benefit-focused phrases.
\item[Formality and confidence] measure polished grammar without contractions and the absence of hedge words or iteration markers.
\item[Emojis] flags the presence of emoji characters.
\end{description}

\paragraph{Content reference patterns} These heuristics capture which specific entities the message references.
\begin{description}
\item[Self-referential preambles] detect body openers like ``This commit adds...''.
\item[Code and file references] identify explicit file paths and systematic enumeration of API symbols.
\item[Learned patterns] match messages against patterns mined from known agentic commits via n-gram mining.
\end{description}

\paragraph{Change scope and composition} These heuristics describe the nature and breadth of what was changed.
\begin{description}
\item[File and type breadth] flags commits touching many files or multiple file types.
\item[Structural refactoring] detect consecutive refactor or rename/move commits that propagate planned architectural changes across a sequence.
\end{description}

\paragraph{Temporal and cross-commit patterns} These heuristics analyze behavior across sequences of commits.
\begin{description}
\item[Burst and cadence] detects rapid commit bursts within short time windows.
\item[Commit-type composition] measures the proportion of commits that are metadata-only (configs, CI, dependency changes).

\item[Stylistic consistency] captures uniform writing style, vocabulary overlap, and consistent formatting across an author's commit history or a sliding window of commits.
\end{description}



\subsection{Classifier training and evaluation}

We train a classifier using XGBoost \cite{chen2016xgboost} on the dataset described above. We define train (80\%), validation (10\%), and test (10\%) splits at the project level to prevent any information leakage between splits. Since negative (human) commits are over-represented in our data, we balance the training and validation sets by downsampling the majority class to achieve an equal number of positive (AI) and negative commits. The test set, however, is evaluated in two configurations: a balanced version to assess performance under ideal conditions, and the original unbalanced version to measure real-world performance at the natural class distribution. This yields the following sample counts:

\begin{itemize}
    \item Balanced training set: 2,690,318 samples (1,345,159 AI, 50\%)
    \item Balanced validation set: 317,216 samples (158,608 AI, 50\%)
    \item Balanced test set: 326,326 samples (163,163 AI, 50\%)
    \item Unbalanced test set: 583,694 samples (163,163 AI, 28\%)
\end{itemize}

For evaluation we report standard classification metrics. The confusion matrix provides the raw counts of true positives, true negatives, false positives, and false negatives, forming the basis for all derived metrics. Accuracy measures the overall fraction of correct predictions, though it can be misleading on the unbalanced test set where the majority class dominates. Precision captures the proportion of AI-positive predictions that are correct, reflecting the trustworthiness of a positive detection. Recall captures the fraction of actual AI-generated commits that are correctly identified, reflecting the classifier's ability to avoid false negatives. We report three variants of the F-score: $F_1$ provides a balanced harmonic mean of precision and recall; $F_2$ weights recall twice as heavily as precision, relevant when missing an AI-generated commit is considered more costly than a false alarm; and $F_{0.5}$ weights precision twice as heavily, relevant when false positives erode user trust and require manual verification.

\section{Results}

\subsection{Classifier performance}

Table~\ref{tab:overall} shows the performance of the commit level classifier on the training, validation and test (both balanced and unbalanced) splits. 

\begin{table*}[ht]
\centering
\small
\caption{Overall performance of the commit level classifier}
\label{tab:overall}
\begin{tabular}{l|rrrr|rr|rrr|r}
\toprule 
Split & TP & FP & FN & TN & Precision & Recall & $F_{1}$ & $F_{0.5}$ & $F_{2}$ & Accuracy \\
\midrule
Training & 1,285,661 & 58,928 & 59,498 & 1,286,231  & 95.62\% & 95.58\% & 95.60\% & 95.61\% & 95.58\% & 95.60\%\\
Validation & 148,411 & 8,767 & 10,197 & 149,841  & 94.42\% & 93.57\% & 93.99\% & 94.25\% & 93.74\% & 94.02\%\\
Test (balanced) & 152,348 & 8,863 & 10,815 & 154,300  & 94.50\% & 93.37\% & 93.93\% & 94.27\% & 93.60\% & 93.97\%\\
\midrule
Test (unbalanced) & 152,348 & 23,259 & 10,815 & 397,272  & 86.76\% & 93.37\% & 89.94\% & 88.00\% & 91.97\% & 94.16\% \\
\bottomrule
\end{tabular}
\end{table*}

Performance of the classifier is higher on the training set than on the validation set, which is to be expected. On the balanced test set, performance is very similar to the validation set, showing that the classifier does not overfit to the validation set. Performance in the balanced cases is high overall, with all metrics exceeding 93\%. 

On the unbalanced test set, performance drops slightly. The overall accuracy is comparable, but the precision in identifying AI-assisted commits drops somewhat as false positives increase in the unbalanced scenario. Still, the performance reaching an $F_1$ of almost 90\% is very good. 

\subsection{Performance on data slices}

To get a more complete picture of the performance, we investigate the performance of the classifier on various slices of the data. In particular, we look at performance in function of the message length, and the commit size.

Table~\ref{tab:by_message_length} shows the performance of the commit level classifier on the unbalanced test set, stratified by the length of the commit messages. Performance in detecting AI-assisted commits with short or medium messages is considerably lower than for long messages, showing that descriptive commit messages provide a lot of signal for the classifier. On the other hand, the classifier has a very high overall accuracy for short messages (where human-authored commits dominate). 
\begin{table*}[ht]
\centering
\small
\caption{Performance on the unbalanced test set, stratified by commit message length}
\label{tab:by_message_length}
\begin{tabular}{l|rrrr|rr|rrr|r}
\toprule 
Message Length & TP & FP & FN & TN & Precision & Recall & $F_{1}$ & $F_{0.5}$ & $F_{2}$ & Accuracy \\
\midrule
Short (0-50 characters) & 6,302 & 880 & 2,454 & 228,689 & 87.75\% & 71.97\% & 79.08\% & 84.06\% & 74.66\% & 98.60\% \\
Medium (50-200 characters) & 33,799 & 9,983 & 5,473 & 133,320 & 77.20\% & 86.06\% & 81.39\% & 78.82\% & 84.13\% & 91.53\% \\
Long (200+ characters) & 112,247 & 12,396 & 2,888 & 35,263 & 90.05\% & 97.49\% & 93.63\% & 91.45\% & 95.91\% & 90.61\% \\
\bottomrule
\end{tabular}
\end{table*}

Table~\ref{tab:by_commit_size} shows the performance of the commit level classifier on the unbalanced test set, stratified by the size of the commits. Performance in detecting AI-assisted commits is more even across slices of the data. There is a tendency for higher performance with larger commits. Overall accuracy drops with commit size, indicating a (limited) rise in false positives for larger commits. 
\begin{table*}[ht]
\centering
\small
\caption{Performance on the unbalanced test set, stratified by commit size}
\label{tab:by_commit_size}
\begin{tabular}{l|rrrr|rr|rrr|r}
\toprule 
Commit Size & TP & FP & FN & TN & Precision & Recall & $F_{1}$ & $F_{0.5}$ & $F_{2}$ & Accuracy \\
\midrule
Tiny (0-5 lines) & 20,112 & 3,650 & 1,766 & 106,801 & 84.64\% & 91.93\% & 88.13\% & 86.00\% & 90.37\% & 95.91\% \\
Small (6-20 lines) & 22,867 & 3,877 & 1,953 & 87,087 & 85.50\% & 92.13\% & 88.69\% & 86.75\% & 90.72\% & 94.96\% \\
Medium (21-100 lines) & 39,872 & 5,793 & 2,895 & 95,022 & 87.31\% & 93.23\% & 90.18\% & 88.44\% & 91.98\% & 93.95\% \\
Large  (101-500 lines) & 39,767 & 5,567 & 2,365 & 63,235 & 87.72\% & 94.39\% & 90.93\% & 88.98\% & 92.97\% & 92.85\% \\
Very Large (501+ lines) & 26,280 & 3,874 & 1,518 & 32,946 & 87.15\% & 94.54\% & 90.70\% & 88.54\% & 92.96\% & 91.66\% \\
\bottomrule
\end{tabular}
\end{table*}

\subsection{Ablations}

Table~\ref{tab:ablations} shows the performance of classifiers trained on subsets of the metrics or heuristics, compared to the original classifier.

We look at the following subset of metrics or heuristics, either removing them or training a classifier on a combination of them (recall the metrics are described above). We consider:

\begin{description}
    \item[Heuristics:] The entire set of heuristics defined on the commit messages.
    \item[Pull requests:] The entire set of pull request metrics. Note that these are defined for only the subset of commits that can be traced back to pull requests.
    \item[File metrics:] Number of files changed in the commit, and per day.
    \item[Line metrics:] Lines added/deleted per commit, per day, or per minute
    \item[Temporal metrics:] Metrics of the time interval between previous and next commits
    \item[Commits and Commits (all):] Commit frequency, message length, and presence of list items. An expanded set (Commits (all)) includes all commit-related metadata: commit metrics in pull requests as well, as well as file, lines, and temporal. 
\end{description}
\begin{table*}[ht]
\centering
\small
\caption{Performance of selected ablations on the unbalanced test set}
\label{tab:ablations}
\begin{tabular}{l|rrrr|rr|rrrr|rr}
\toprule 
Selected Metrics & TP & FP & FN & TN & Prec. & Recall & $F_{1}$ & $F_{0.5}$ & $F_{2}$ & $\Delta F_{1}$ & Acc. & $\Delta$ Acc.\\
\midrule
All metrics (original) & 152,348 & 23,259 & 10,815 & 397,272 & 86.76\% & 93.37\% & 89.94\% & 88.00\% & 91.97\% & 0.00\% & 94.16\% & 0.00\% \\
\midrule
No File Metrics & 152,418 & 23,084 & 10,745 & 397,447 & 86.85\% & 93.41\% & 90.01\% & 88.09\% & 92.02\% & 0.07\% & 94.20\% & 0.04\% \\
No Line Metrics & 150,631 & 21,278 & 12,532 & 399,253 & 87.62\% & 92.32\% & 89.91\% & 88.52\% & 91.34\% & -0.03\% & 94.21\% & 0.05\% \\
No Temporal & 151,611 & 25,977 & 11,552 & 394,554 & 85.37\% & 92.92\% & 88.99\% & 86.78\% & 91.31\% & -0.95\% & 93.57\% & -0.59\% \\
No Pull Requests & 150,466 & 26,894 & 12,697 & 393,637 & 84.84\% & 92.22\% & 88.37\% & 86.22\% & 90.64\% & -1.57\% & 93.22\% & -0.94\% \\
No Commits & 151,148 & 28,331 & 12,015 & 392,200 & 84.21\% & 92.64\% & 88.23\% & 85.77\% & 90.82\% & -1.71\% & 93.09\% & -1.07\% \\
No Commits All & 149,111 & 38,395 & 14,052 & 382,136 & 79.52\% & 91.39\% & 85.04\% & 81.64\% & 88.74\% & -4.90\% & 91.01\% & -3.15\% \\
No Heuristics & 151,638 & 47,991 & 11,525 & 372,540 & 75.96\% & 92.94\% & 83.60\% & 78.84\% & 88.96\% & -6.34\% & 89.80\% & -4.36\% \\
\midrule
Only Heuristics & 144,959 & 40,800 & 18,204 & 379,731 & 78.04\% & 88.84\% & 83.09\% & 79.98\% & 86.45\% & -6.85\% & 89.89\% & -4.27\% \\
Commits, Files, Lines, Temporal & 147,436 & 48,027 & 15,727 & 372,504 & 75.43\% & 90.36\% & 82.22\% & 78.01\% & 86.92\% & -7.72\% & 89.08\% & -5.08\% \\
Commits, Files, Lines & 144,914 & 57,992 & 18,249 & 362,539 & 71.42\% & 88.82\% & 79.17\% & 74.33\% & 84.69\% & -10.77\% & 86.94\% & -7.22\% \\
\bottomrule
\end{tabular}
\end{table*}

\paragraph{Impact of single sets of metrics}
Table~\ref{tab:ablations} shows that removing most sets of metrics has an impact. File and line metrics have minimal impact, with all other metric sets affecting performance (in terms of $F_1$) by close to 1\% or more. The impact of removing the large number of pull request metrics is limited to only 1.57\%, because these metrics are defined for a fraction of the commits only ($\approx$ 30\%), so the classifiers learns not to rely on them in any case. 

Removing all the commit-level metadata (commits (all)) has a significant impact, impacting $F_1$ by almost 5\%. Removing all the heuristics (primarily based on analyzing the commit message content), impacts $F_1$ by more than 6\%.

\paragraph{Classifiers trained on subsets of metrics}

A classifier trained on only the heuristics has a comparable (if slightly worse) performance to a classifier trained on all the metrics, but no heuristics (83.09\% vs 83.60\%). Looking at the performance in more details, the classifier trained on heuristics only has a greater precision, a lower recall, and a comparable accuracy.

We also investigate classifiers trained on small subsets of metrics (commits, files, and lines, with or without temporal metrics). A classifier trained on commits, files and lines only degrades $F_1$ by more than 10\%, while adding temporal metrics reduces this to 7.72\%.





\section{Discussion}

\subsection{Limitations}
This work has several limitations. 

\paragraph{True secret agents.} The classifier is trained on visible secret agent activity, that is masked. This is the only possible option we have found to build a training dataset, with a good enough degree of certainty that AI-assisted commits are clearly identified. Nevertheless, it has some limitations:

\begin{itemize}
    \item Some commits that we label as human-authored may be ``true secret agents'' commits. This would manifest as mislabeled data (gold labels that are false negatives). We try to limit this by selecting negative commits from early 2025, where agents were not popular yet. Nevertheless, it is likely that we have false negatives in our gold labels, which would cause misclassifications when train on misclassified commits, and would also impact measured performance (since ``true positives'' could be classified as ``false positives'' if we trust an incorrect gold label.
    \item In addition, ``true secret agents'' commits may be different from the commits we train on. The most significant way this could be is if a developer uses coding agents to generate code, but commits manually, and composes their commit messages by hand. Since many features rely on agent-generated commit messages, these would be likely to be misclassified. We can hypothesize that this might already affect performance, since the classifier is worse for shorter messages. We experimented with data augmentation techniques such as artificially truncating the message (to simulate a terser, human-authored commit), but found little benefit so far. A possible mitigation for this is that we expect that increased usage of agents will be accompanied by a reduction in manual commits.
\end{itemize}

\paragraph{No past commits.} One possible solution to avoid misclassification of negative commits is to ensure that negative commits are not AI-assisted by going further in the past. We considered this approach, but did not implement it yet. One possible downside of this would be that there could be other differences between commits from the past (i.e., if we want to avoid also Copilot commits, we would need to select commits from 2020 or earlier) and the commits we train on (from 2025 and 2026). We were careful not to include the commit timestamps, but other differences are still possible, which is why we did not implement this yet.

\paragraph{No diff-level or file-level features.} For simplicity and to help scaling to very large datasets, we do not consider metrics that require more data, such as full diffs, or file contents. It is easy to see how these metrics could be beneficial: for instance, knowing that the repository has an AGENTS.md file would be a strong signal. On the other hand relying on these features might reduce the ability to detect ``true secret agents'' projects that have neither commits, nor agent files in their repository.

\subsection{Future work}
There is ample future work, which is why we plan to extend this work significantly.

\paragraph{Improve the classifier.} While the classifier has a high performance, it could be further improved. We plan to study more closely the cost/benefit ratio of adding other data sources such as diffs, or information from the file system, such as presence of agents guidance files. Another possibility is to identify mislabelled data using the classifier itself, to improve dataset quality.

\paragraph{Dynamic thresholds.} At the moment, the classifier operates with a set probability threshold for all commits. We have encouraging results with a dynamic threshold approach. By itself, the classifier has very limited visibility on the whole project history, even if this information would be valuable. Intuitively, if we believe that the project has adopted coding agent extensively, then we want to maximize the \emph{recall} of the approach (finding as many AI-assisted commits as possible, by lowering the threshold). On the other hand, if we believe that the project has not adopted coding agents, then we want to maximize the \emph{precision} of the approach (making as few false alarms as possible, by raising the threshold used by the classifier). Early results indicate that an approach that dynamically adapts the threshold based on bayesian priors over the previous commits can improve the performance by $\approx$ 2\%. 

\paragraph{Can we find ``true secret agents''?} Once we finish working on the classifier, we will apply it to test the extent in which it can find ``true secret agents'': projects for which we know that they are using agents, even if the repository does not contain such clues. For instance, the Prime Radiant company states that (regarding projects on their GitHub organizations) ``Many of them are tools for folks who make software, but \emph{not a single one of them has been coded by a human}.'' \cite{primeradiant_2026_working_on}. As a further validation of this, we plan to apply our classifier to the full dataset of commits that we have built, and manually inspect projects that our previous study \cite{robbes2026agentic} classified as ``non-adopters'' that have a high proportion of commits detected by our classifier, to determine if these projects are ``true secret agents''. 

\paragraph{Revisiting our studies of agentic adoption.} Finally, we plan to revisit the findings of our studies of agentic adoption \cite{robbes2026agentic, robbes2026very}, in order to obtain a better estimate of the true adoption of coding agents over time, and, in particular, better insights about its intensity in terms of commit ratios. Anecdotally, we are aware of some projects that appear to have a complete drop in their commit-level usage of coding agents; being able to differentiate the projects that stopped using coding agents from the ones that merely stopped the agent from signing their commits would be extremely useful. As a side effect, we will update the datasets we have produced as part of these studies to include the results of the commit classifier.

\section{Conclusion}

Coding agents have rapidly transitioned from experimental tools to a mainstream practice, with adoption rates increasing rapidly. This shift represents a fundamental change in software engineering, enabling agents to autonomously handle tasks ranging from bug fixes to full-scale codebase ports. MSR studies of coding agent traces at scale offer a very promising way to study this paradigm shift at scale. However, coding agent activity is often partially observable, with ``secret agents'' leaving no explicit traces, which complicates both large-scale empirical studies and project governance. 

This work introduces the first approach to detect such covert activity using lightweight repository metrics, enabling scalable classification of agent-authored commits. While our classifier demonstrates strong performance, limitations remain, including potential mislabeling in the training data due to hard to detect ``true secret agents'' and the exclusion of richer features like diffs or file contents. Future work involves refining the classifier with dynamic thresholds, incorporating additional data sources, and validating its ability to uncover hidden agent usage in projects. Finally, by revisiting our previous adoption studies with these insights, we aim to provide a clearer picture of the true prevalence and impact of coding agents. 


\balance
\bibliographystyle{ACM-Reference-Format}
\bibliography{bib}

@article{daniotti2026using,
  title={Who is using AI to code? Global diffusion and impact of generative AI},
  author={Daniotti, Simone and Wachs, Johannes and Feng, Xiangnan and Neffke, Frank},
  journal={Science},
  pages={eadz9311},
  year={2026},
  publisher={American Association for the Advancement of Science}
}

@inproceedings{idialu2024a, series={MSR ’24},
   title={Whodunit: Classifying Code as Human Authored or GPT-4 Generated - A case study on CodeChef problems},
   url={http://dx.doi.org/10.1145/3643991.3644926},
   DOI={10.1145/3643991.3644926},
   booktitle={Proceedings of the 21st International Conference on Mining Software Repositories},
   publisher={ACM},
   author={Idialu, Oseremen Joy and Mathews, Noble Saji and Maipradit, Rungroj and Atlee, Joanne M. and Nagappan, Mei},
   year={2024},
   month=Apr, pages={394–406},
   collection={MSR ’24} }

@article{nguyen2024a, author = {Nguyen, Phuong T. and Di Rocco, Juri and Di Sipio, Claudio and Rubei, Riccardo and Di Ruscio, Davide and Di Penta, Massimiliano}, title = {GPTSniffer: A CodeBERT-based classifier to detect source code written by ChatGPT}, year = {2024}, issue_date = {Aug 2024}, publisher = {Elsevier Science Inc.}, address = {USA}, volume = {214}, number = {C}, issn = {0164-1212}, url = {https://doi.org/10.1016/j.jss.2024.112059}, doi = {10.1016/j.jss.2024.112059}, journal = {J. Syst. Softw.}, month = aug, numpages = {17} }

@inproceedings{wang2024a, author = {Jian Wang and Liu, Shangqing and Xie, Xiaofei and Li, Yi}, title = {An Empirical Study to Evaluate AIGC Detectors on Code Content}, year = {2024}, isbn = {9798400712487}, publisher = {Association for Computing Machinery}, address = {New York, NY, USA}, url = {https://doi.org/10.1145/3691620.3695468}, doi = {10.1145/3691620.3695468}, booktitle = {Proceedings of the 39th IEEE/ACM International Conference on Automated Software Engineering}, pages = {844–856}, numpages = {13}, location = {Sacramento, CA, USA}, series = {ASE '24} }

@inproceedings{suh2025a, author = {Suh, Hyunjae and Tafreshipour, Mahan and Li, Jiawei and Bhattiprolu, Adithya and Ahmed, Iftekhar}, title = {An Empirical Study on Automatically Detecting AI-Generated Source Code: How Far Are We?}, year = {2025}, isbn = {9798331505691}, publisher = {IEEE Press}, url = {https://doi.org/10.1109/ICSE55347.2025.00064}, doi = {10.1109/ICSE55347.2025.00064}, booktitle = {Proceedings of the IEEE/ACM 47th International Conference on Software Engineering}, pages = {859–871}, numpages = {13}, location = {Ottawa, Ontario, Canada}, series = {ICSE '25} }

@misc{demirok2025a,
      title={MultiAIGCD: A Comprehensive dataset for AI Generated Code Detection Covering Multiple Languages, Models,Prompts, and Scenarios}, 
      author={Basak Demirok and Mucahid Kutlu and Selin Mergen},
      year={2025},
      eprint={2507.21693},
      archivePrefix={arXiv},
      primaryClass={cs.SE},
      url={https://arxiv.org/abs/2507.21693}, 
}

@inproceedings{shi2025a,
author = {Shi, Yuling and Zhang, Hongyu and Wan, Chengcheng and Gu, Xiaodong},
title = {Between Lines of Code: Unraveling the Distinct Patterns of Machine and Human Programmers},
year = {2025},
isbn = {9798331505691},
publisher = {IEEE Press},
url = {https://doi.org/10.1109/ICSE55347.2025.00005},
doi = {10.1109/ICSE55347.2025.00005},
booktitle = {Proceedings of the IEEE/ACM 47th International Conference on Software Engineering},
pages = {1628–1639},
numpages = {12},
location = {Ottawa, Ontario, Canada},
series = {ICSE '25}
}

@inproceedings{ashkenizi2025a, author = {Ashkenazi, Maor and Brenner, Ofir and Shohet, Tal Furman and Treister, Eran}, title = {Zero-Shot Detection of LLM-Generated Code via Approximated Task Conditioning}, year = {2025}, isbn = {978-3-032-06077-8}, publisher = {Springer-Verlag}, address = {Berlin, Heidelberg}, url = {https://doi.org/10.1007/978-3-032-06078-5_11}, doi = {10.1007/978-3-032-06078-5_11}, booktitle = {Machine Learning and Knowledge Discovery in Databases. Research Track: European Conference, ECML PKDD 2025, Porto, Portugal, September 15–19, 2025, Proceedings, Part IV}, pages = {187–204}, numpages = {18}, location = {Porto, Portugal} }

@inproceedings{Xu2024a, author = {Xu, Zhenyu and Sheng, Victor S.}, title = {Detecting AI-generated code assignments using perplexity of large language models}, year = {2024}, isbn = {978-1-57735-887-9}, publisher = {AAAI Press}, url = {https://doi.org/10.1609/aaai.v38i21.30361}, doi = {10.1609/aaai.v38i21.30361}, booktitle = {Proceedings of the Thirty-Eighth AAAI Conference on Artificial Intelligence and Thirty-Sixth Conference on Innovative Applications of Artificial Intelligence and Fourteenth Symposium on Educational Advances in Artificial Intelligence}, articleno = {2638}, numpages = {8}, series = {AAAI'24/IAAI'24/EAAI'24} }

@inproceedings{ramachandra2026a, author = {Ramachandra, Aryan and Chaudhary, Suhani and Tran, Justin and Desai, Riti and Pang, Ashley and Salloum, Mariam}, title = {Detecting AI-Generated Code in Introductory Programming Courses}, year = {2026}, isbn = {9798400722561}, publisher = {Association for Computing Machinery}, address = {New York, NY, USA}, url = {https://doi.org/10.1145/3770762.3772522}, doi = {10.1145/3770762.3772522}, booktitle = {Proceedings of the 57th ACM Technical Symposium on Computer Science Education V.1}, pages = {894–900}, numpages = {7}, location = {USA}, series = {SIGCSE TS 2026} }

@inproceedings{elkan2008learning,
  title={Learning classifiers from only positive and unlabeled data},
  author={Elkan, Charles and Noto, Keith},
  booktitle={Proceedings of the 14th ACM SIGKDD international conference on Knowledge discovery and data mining},
  pages={213--220},
  year={2008}
}

@misc{ji2026a,
      title={An Exploratory Study on LLM-Generated Code and Comments in Code Repositories}, 
      author={Yongyi Ji and Jiaji Wang and Yi Zhou and Fuxiang Chen and Hongji Yang},
      year={2026},
      eprint={2607.01867},
      archivePrefix={arXiv},
      primaryClass={cs.SE},
      url={https://arxiv.org/abs/2607.01867}, 
}

@misc{psf_requests_ai_policy,
  author = {{Python Software Foundation}},
  title = {AI Policy for the \texttt{requests} Repository},
  year = {2026},
  url = {https://github.com/psf/requests/blob/f361ead047be5cb873174218582f7d8b9fcd9f49/.github/AI_POLICY.md},
  note = {GitHub repository: \texttt{psf/requests}, commit f361ead047be5cb873174218582f7d8b9fcd9f49},
  urldate = {2026-08-02}
}

@misc{kubernetes_ai_guidance,
  author = {{Kubernetes Documentation}},
  title = {AI Guidance for Pull Requests in \texttt{Kubernetes} Documentation},
  year = {2026},
  url = {https://www.kubernetes.dev/docs/guide/pull-requests/#ai-guidance},
  note = {Official Kubernetes documentation: Pull Request AI Guidance},
  urldate = {2026-08-02}
}

@misc{systemd_ai_guidance,
  author = {{systemd Authors}},
  title = {Contributing Guidelines for systemd},
  year = {2026},
  url = {https://github.com/systemd/systemd/blob/afff448cf47659a91a8b2ba74e26449dead48f32/docs/CONTRIBUTING.md},
  urldate = {2026-08-02}
}

@misc{k3s_contributing,
  author = {{k3s Authors}},
  title = {Contributing Guidelines for the \texttt{k3s} Repository},
  year = {2026},
  url = {https://github.com/k3s-io/k3s/blob/0cd872ed9b8d8da005d3b4cc87f84b31f99bec2d/CONTRIBUTING.md},
  note = {GitHub repository: \texttt{k3s-io/k3s}, commit 0cd872ed9b8d8da005d3b4cc87f84b31f99bec2d},
  urldate = {2026-08-02}
}

@misc{claude_synthID,
  author = {{Anthropic}},
  title = {How Claude’s text watermark works},
  year = {2026},
  url = {https://www.anthropic.com/news/claude-text-watermark},
  urldate = {2026-08-18}
}

@article{hora2026ai,
  title={AI Policy, Disclosure, and Human in the Loop: How Are Contribution Guidelines Adapting to GenAI?},
  author={Hora, Andre and Robbes, Romain},
  journal={arXiv preprint arXiv:2605.16706},
  year={2026}
}

@misc{copilotbugreport,
  author = {Christian Helle},
  title = {copilot-cli issue \# 3181},
  year = {2026},
  url = {https://github.com/github/copilot-cli/issues/3181},
  urldate = {2026-08-18}
}

@misc{rsyncbugreport,
  author = {II-Paulus-II},
  title = {Rsync issue \# 929},
  year = {2026},
  url = {https://github.com/RsyncProject/rsync/issues/929},
  urldate = {2026-08-18}
}

@mist{hncomment,
    author = {thorum},
    title = {Comment on Rsync issue \# 929},
    year = {2026},
    url = {https://news.ycombinator.com/item?id=48416375},
    urldate = {2026-08-18}
}

@misc{primeradiant_2026_working_on,
  author = {{Primeradiant}},
  title = {What We Are Working On},
  year = {2026},
  url = {https://primeradiant.com/blog/2026/what-we-are-working-on.html},
  note = {Blog post by Primeradiant},
  urldate = {2026-08-02}
}

@misc{ghaleb2026a,
      title={Fingerprinting AI Coding Agents on GitHub}, 
      author={Taher A. Ghaleb},
      year={2026},
      eprint={2601.17406},
      archivePrefix={arXiv},
      primaryClass={cs.SE},
      url={https://arxiv.org/abs/2601.17406}, 
}

@article{robbes2026agentic,
author = {Robbes, Romain and Matricon, Th\'{e}o and Degueule, Thomas and Hora, Andre and Zacchiroli, Stefano},
title = {Agentic Much? Adoption of Coding Agents on GitHub},
year = {2026},
publisher = {Association for Computing Machinery},
address = {New York, NY, USA},
issn = {1049-331X},
url = {https://doi.org/10.1145/3822180},
doi = {10.1145/3822180},
note = {Just Accepted},
journal = {ACM Trans. Softw. Eng. Methodol.},
month = jun
}

@inproceedings{robbes2026promises,
  title={Promises, Perils, and (Timely) Heuristics for Mining Coding Agent Activity},
  author={Robbes, Romain and Matricon, Th{\'e}o and Degueule, Thomas and Hora, Andre and Zacchiroli, Stefano},
  booktitle={MSR 2026-23rd IEEE Working Conference on Mining Software Repositories},
  year={2026}
}

@article{robbes2026very,
  title={Agentic Very Much! Adoption of Coding Agent in New GitHub Projects},
  author={Robbes, Romain and Matricon, Th{\'e}o and Degueule, Thomas and Hora, Andre and Zacchiroli, Stefano},
  journal={arXiv preprint arXiv:2606.07448},
  year={2026}
}

@article{prenner2021making,
  title={Making the most of small software engineering datasets with modern machine learning},
  author={Prenner, Julian Aron and Robbes, Romain},
  journal={IEEE Transactions on Software Engineering},
  volume={48},
  number={12},
  pages={5050--5067},
  year={2021},
  publisher={IEEE}
}

@inproceedings{devlin2019bert,
  title={Bert: Pre-training of deep bidirectional transformers for language understanding},
  author={Devlin, Jacob and Chang, Ming-Wei and Lee, Kenton and Toutanova, Kristina},
  booktitle={Proceedings of the 2019 conference of the North American chapter of the association for computational linguistics: human language technologies, volume 1 (long and short papers)},
  pages={4171--4186},
  year={2019}
}

@inproceedings{chen2016xgboost,
  title={Xgboost: A scalable tree boosting system},
  author={Chen, Tianqi and Guestrin, Carlos},
  booktitle={Proceedings of the 22nd acm sigkdd international conference on knowledge discovery and data mining},
  pages={785--794},
  year={2016}
}

@inproceedings{he2026a, series={MSR ’26},
   title={Speed at the Cost of Quality: How Cursor AI Increases Short-Term Velocity and Long-Term Complexity in Open-Source Projects},
   url={http://dx.doi.org/10.1145/3793302.3793349},
   DOI={10.1145/3793302.3793349},
   booktitle={Proceedings of the 23rd International Conference on Mining Software Repositories},
   publisher={ACM},
   author={He, Hao and Miller, Courtney and Agarwal, Shyam and Kästner, Christian and Vasilescu, Bogdan},
   year={2026},
   month=Apr, pages={181–193},
   collection={MSR ’26} }

@misc{lulla2026a,
      title={On the Impact of AGENTS.md Files on the Efficiency of AI Coding Agents}, 
      author={Jai Lal Lulla and Seyedmoein Mohsenimofidi and Matthias Galster and Jie M. Zhang and Sebastian Baltes and Christoph Treude},
      year={2026},
      eprint={2601.20404},
      archivePrefix={arXiv},
      primaryClass={cs.SE},
      url={https://arxiv.org/abs/2601.20404}, 
}

@article{dathathri2024scalable,
  title={Scalable watermarking for identifying large language model outputs},
  author={Dathathri, Sumanth and See, Abigail and Ghaisas, Sumedh and Huang, Po-Sen and McAdam, Rob and Welbl, Johannes and Bachani, Vandana and Kaskasoli, Alex and Stanforth, Robert and Matejovicova, Tatiana and others},
  journal={Nature},
  volume={634},
  number={8035},
  pages={818--823},
  year={2024},
  publisher={Nature Publishing Group UK London}
}

@inproceedings{di2017software,
  title={Software Heritage: Why and how to preserve software source code},
  author={Di Cosmo, Roberto and Zacchiroli, Stefano},
  booktitle={iPRES 2017-14th International Conference on Digital Preservation},
  pages={1--10},
  year={2017}
}

\end{document}